\documentclass[12pt]{spieman}

\usepackage{amsmath,amsfonts,amssymb}
\usepackage{bm}

\usepackage{graphicx}
\usepackage{array}

\usepackage{setspace}
\usepackage{tocloft}
\usepackage{lineno}
\usepackage{color}

\title{MLP Classification of cWB Triggers for Core-Collapse Supernovae Searches with a Single LIGO Detector}

\author[a]{Gabriel M. R. Barbosa}
\author[b]{Yanyan Zheng}
\author[b]{Marco Cavaglià}
\author[a]{Odylio Denys Aguiar}

\affil[a]{Astrophysics Division, National Institute for Space Research (INPE), SP, Brasil}
\affil[b]{Institute of Multi-messenger Astrophysics and Cosmology, Missouri University of Science and Technology, MO, USA}

\cftpagenumbersoff{figure}
\cftpagenumbersoff{table} 
\begin{document} 
\maketitle

\begin{abstract}
Machine learning techniques have emerged as powerful tools across various scientific contexts, including gravitational-wave data analysis. Their application can improve the characterization of the search background and suppress transient noise artifacts, thereby refining searches for gravitational-wave signals. To date, gravitational-wave sources directly observed by ground-based interferometers have been associated only with compact binary coalescences. The search for gravitational waves from core-collapse supernovae (CCSNe), expected as burst transients, remains particularly challenging because of the complex and highly variable nature of their signals, which limits the applicability of matched-filtering techniques. Furthermore, gravitational-wave detectors do not operate jointly at all times; therefore, a nearby CCSN may occur while only a single interferometer is active, preventing the use of inter-detector coincidence and coherence information. In this work, we investigate a neural-network approach for single-interferometer CCSN searches based on coherent WaveBurst trigger-level information. Simulated CCSN signals are injected into single-interferometer LIGO data, and a Multi-Layer Perceptron is trained to distinguish signal-like triggers from transient noise. Across three SNR-filtered configurations, the classifiers achieve $F_1$-scores between 0.95 and 0.98 and ROC-AUC values between 0.9972 and 0.9993. The method is further applied to LIGO Livingston triggers associated with SN~2023ixf, demonstrating its use as a computationally lightweight classification and triage stage for single-interferometer CCSN burst searches.
\end{abstract}


{\noindent \footnotesize\textbf{*}G. M. R. Barbosa: \linkable{gabriel.rodrigues@inpe.br} }

\begin{spacing}{1}   

\section{Introduction}\label{sec:introduction}

Since the first direct detection of gravitational waves (GWs) \citep{PhysRevLett.116.061102}, the LIGO--Virgo--KAGRA (LVK) Collaboration has expanded the number of observed GW transients to hundreds of events, with the most recent catalog released to date, GWTC-6.0, containing 490 candidates associated with compact binary coalescences (CBCs) \citep{GWTC6_2026}. Ground-based GW searches broadly target four major signal classes: CBCs, continuous waves (CWs) from long-lived sources such as rotating neutron stars \citep{piccinni2022status}, stochastic gravitational-wave backgrounds produced by the superposition of unresolved sources or cosmological processes \citep{Christensen_2019}, and short-duration burst signals associated with transient phenomena \citep{PhysRevD.107.062002}. To date, direct GW detections have been associated with CBCs, while the other classes remain the subject of increasingly sensitive searches. Burst sources, particularly core-collapse supernovae (CCSNe), remain especially challenging because their gravitational-wave signals can exhibit substantial morphological variability and cannot be described by a single family of waveform templates. Consequently, matched-filtering techniques, which rely on accurate prior knowledge of the expected waveform, are not generally suitable for CCSN searches \citep{Maggiore:2007ulw,abdikamalov2022gravitational}.

Before waveform morphology, the practical detectability of CCSN gravitational-wave signals depends strongly on the underlying emission mechanism. Results from recent optically targeted searches show that signals from neutrino-driven explosion simulations are typically detectable only up to a few kiloparsecs, with the most favorable cases approaching the Galactic Center scale. Magnetorotationally driven explosions, which generally produce stronger GW emission, can extend the reach beyond the Galactic Center, with some scenarios yielding nonzero detection probability even at the distance of the Large Magellanic Cloud. These results emphasize that, even for astrophysically nearby CCSNe, detectability remains strongly dependent on the physical mechanism responsible for the GW emission \cite{szczepanczyk2024optically}.

Because CCSNe are rare events in our vicinity and their signals are only weakly modeled, searches can benefit substantially from external electromagnetic information. In optically triggered searches, observations from conventional telescopes are used to restrict the analysis to a known sky position and to a limited time interval in which the core collapse is expected to occur. Target selection is therefore guided by source proximity, temporal localization through an event-specific on-source window (OSW), and the availability of sufficient high-quality detector data for background estimation \cite{Abbott_2020_O1O2SN,szczepanczyk2024optically}. This strategy was adopted in the O1--O2 optically targeted search, which analyzed CCSNe within approximately 20~Mpc using compact OSWs and sufficient coincident detector coverage for background estimation. The subsequent O3 search extended the analysis to a larger CCSN sample within approximately 30~Mpc while retaining the same general principles of proximity, temporal localization, and detector-data availability. More recently, a dedicated search for gravitational waves associated with SN 2023ixf, one of the closest CCSNe observed in the past decade with the distance of 6.7 Mpc, was conducted using data from the fifteenth engineer run before the fourth observing run (O4), further extending these efforts \cite{Abac_2025}. No statistically significant GW candidate associated with the analyzed CCSNe was identified in either campaign \cite{Abbott_2020_O1O2SN,szczepanczyk2024optically}.

A further major challenge for these searches arises from the non-Gaussian transient noise in ground-based interferometers. These short-duration transients, commonly referred to as glitches, can exhibit amplitudes and time-frequency morphologies comparable to those of genuine astrophysical transients. Their origins include anthropogenic activity near the detector site, environmental disturbances such as microseisms and thunderstorms, and instrumental couplings \cite{Davis_2021}.  In addition to obscuring or mimicking potential GW signals, glitches overlapping astrophysical events can bias the recovery of astrophysical source properties, as investigated by \citet{Powell_2018} and \citet{Assessing2024}. More importantly for unmodeled burst searches, the population of glitches contributes directly to the search background, limiting the statistical significance that can be assigned to candidate events \cite{Abbott_2020,Cavaglia_2020}.

In this context, machine-learning (ML) techniques have attracted increasing attention in gravitational~-wave data analysis, with applications ranging from noise suppression to signal detection and characterization \cite{cuoco_applications_2024}. In particular, ML methods have been explored for the identification and classification of transient detector noise, including spectrogram-based glitch classification through Gravity Spy \cite{Zevin_2017}, Random Forest classifiers \cite{Shah_2023}, Genetic Programming \cite{Cavaglia_2020}, and deep-learning approaches \cite{iess2020core}. More directly related to the present work, \citet{Antelis_2022} applied linear discriminant analysis (LDA) and support vector machines (SVMs) to coherent WaveBurst (cWB) reconstruction parameters as supervised follow-up classifiers for CCSN searches, including single-detector configurations. In contrast, the present analysis employs a compact Multi-Layer Perceptron (MLP) operating on a ten-dimensional cWB trigger representation and applies the resulting classifiers to the single-interferometer follow-up of SN~2023ixf. More recently, \citet{Chen_2026} introduced a deep-learning framework operating directly on detector strain and also investigated CCSN classification under single-detector conditions. These developments motivate the use of supervised classification as an additional tool for reducing the transient-noise background in burst searches.

Beyond these challenges, this work is additionally motivated by an operational constraint that is often treated only implicitly: the network duty factor. In practice, the interferometer network does not operate in full coincidence for a substantial fraction of the observing time. As a result, reduced detector configurations are common and, in particular, single-interferometer operation occurs frequently. During O4a, O4b, and O4c, the detector network operated in a single-interferometer configuration for 29.7\%, 20.8\%, and 13.9\% of the respective run intervals \citep{detchar_summary}.

For burst searches, the single-detector regime is particularly challenging because the most effective background-rejection mechanisms rely on multi-detector coherence and consistency tests \cite{Klimenko_2008,DRAGO2021100678}. When only one interferometer is available, coincidence-based validation is no longer possible, and the distinction between genuine CCSN-like bursts and glitch-like triggers becomes substantially more difficult. Furthermore, given the rarity of CCSNe in our Galaxy and the marginal intragalactic sensitivity of current interferometers \cite{abdikamalov2022gravitational,szczepanczyk2024optically}, maximizing scientific return under this single-detector observing configuration requires analysis strategies that remain informative even in the absence of coincidence information.

Against this background, this work asks how effectively a compact MLP operating on cWB trigger-level parameters can distinguish simulated CCSN signals from transient noise in a single-interferometer setting, and whether such a classifier can provide a practical triage stage for targeted CCSN follow-up analyses.

In particular, we investigate an MLP using ten cWB event-level features, examine its performance under different signal SNR thresholds, and apply the trained classifiers to LIGO Livingston triggers associated with SN~2023ixf. The analysis, therefore, focuses on the performance and practical application of this specific trigger-level neural-network implementation rather than on establishing the general feasibility of supervised ML for cWB follow-up.

\begin{figure}[htbp]
    \centering
    \includegraphics[width=1\linewidth]{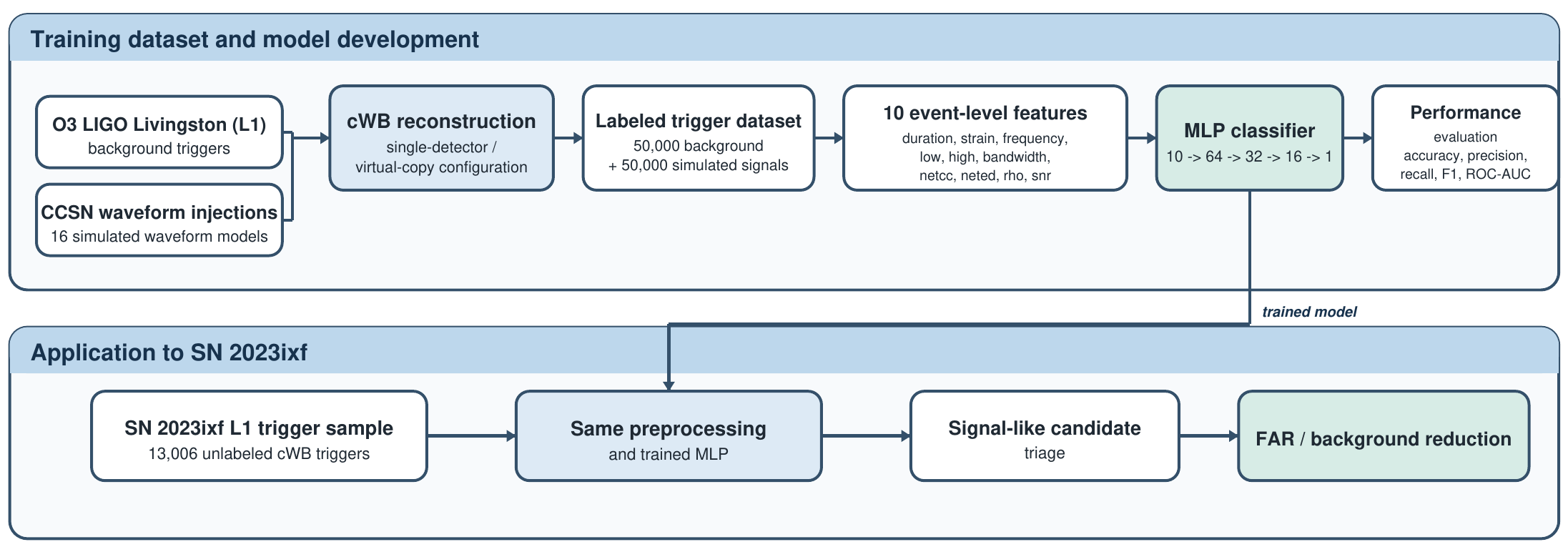}
    \caption{Schematic overview of the analysis workflow adopted in this work. O3 LIGO Livingston data and simulated CCSN waveform injections are processed with cWB to construct the labeled trigger dataset. Ten event-level cWB features are then used as inputs to the MLP classifier, whose performance is evaluated on held-out data. The trained model and the corresponding preprocessing procedure are subsequently applied to the unlabeled SN~2023ixf L1 trigger sample for signal-like candidate triage and assessment of the residual search background.}
    \label{fig:workflow_overview}
\end{figure}

For clarity, Figure~\ref{fig:workflow_overview} provides a schematic overview of the analysis workflow, from the construction of the cWB trigger dataset and MLP training to the subsequent application of the trained classifier to the SN~2023ixf trigger sample.

In the remainder of this paper we first describe the CCSN burst-search framework and the coherent WaveBurst pipeline adopted in this work. We then present the construction of the single-detector dataset and the neural-network classification method, followed by an evaluation of its performance under different signal-to-noise (SNR) thresholds. Finally, we apply the trained classifiers to LIGO Livingston (L1) data associated with the SN~2023ixf follow-up and assess their impact on the residual search background.

\section{Core-Collapse Supernovae and the coherent WaveBurst Pipeline}
\label{sec:ccsne_cwb}

\subsection{CCSN and Simulated Waveform Catalog}
\label{sec:ccsn_waveforms}

For stars with $M \gtrsim 8 M_{\odot}$, successive fusion stages eventually lead to the formation of an iron core that can no longer be supported against gravitational collapse \cite{alsabti_handbook_2017}. During core collapse, temperatures reach $\sim 10^{10}$~K, while photodisintegration of iron nuclei and electron capture on nuclei and free protons remove thermal and electron-degeneracy pressure, accelerating the contraction \cite{abdikamalov2022gravitational}. If the collapse develops sufficient deviations from spherical symmetry, the associated time-varying mass quadrupole can produce a gravitational-wave signal \cite{shapiro_black_2008}.

Depending on the progenitor properties and collapse dynamics, CCSN gravitational-wave signals can exhibit substantially different morphologies. The case of rapid rotating progenitors, for instance, may produce a comparatively well-defined burst associated with core bounce, while post-bounce hydrodynamic instabilities, such as convection or the Standing Accretion Shock Instability (SASI), can generate a more complex and partially stochastic signal. Such diversity makes it difficult to describe CCSN signals with a single robust family of waveform templates that can be easily parameterized, and therefore motivates the use of unmodeled or poorly modeled search methods \cite{alsabti_handbook_2017,abdikamalov2022gravitational}.

The signal class adopted in this work is constructed from a catalog of 16 CCSN gravitational-wave models obtained from three-dimensional numerical simulations. Rather than representing a single explosion mechanism or a restricted progenitor configuration, the catalog includes waveforms associated with different progenitor masses, rotational properties, hydrodynamical instabilities, explosion outcomes, and emission mechanisms. The selected set reflects waveform families that were representative of contemporary CCSN burst searches at the time this analysis was developed, with substantial overlap with the numerical models employed in O3 targeted searches and with the waveform landscape available around the SN~2023ixf follow-up. The catalog is therefore not intended as an exhaustive representation of all currently available CCSN simulations, but as a physically diverse sample of the signal morphologies relevant to recent burst-search analyses. Table~\ref{tab:ccsn_waveform_catalog} summarizes the 16 models used to construct the signal class.

\begin{table}[htbp]
    \centering
    \caption{CCSN gravitational-wave models used to construct the simulated signal class. The catalog spans different progenitor properties and GW emission mechanisms representative of the waveform diversity considered in contemporary CCSN burst searches.}
    \label{tab:ccsn_waveform_catalog}
    \small
    \setlength{\tabcolsep}{4pt}
    \setlength{\extrarowheight}{1pt}
    \renewcommand{\arraystretch}{1.05}
    \begin{tabular}{@{}p{0.09\linewidth}p{0.13\linewidth}p{0.56\linewidth}p{0.13\linewidth}@{}}
        \hline
        \textit{Model} &
        \textit{Progenitor} &
        \textit{Main GW characteristics} &
        \textit{Reference} \\
        \hline

        s11.2 &
        $11.2\,M_{\odot}$ &
        High-frequency emission dominated by post-shock/PNS convection, with no prominent low-frequency SASI component &
        \cite{andresen2017gravitational} \\

        SFHx &
        $15\,M_{\odot}$ &
        Rising high-frequency PNS component together with quasi-periodic SASI emission at $\sim100$--$200$ Hz &
        \cite{kuroda2016new} \\

        D15 &
        $15\,M_{\odot}$ &
        High-frequency emission from deep PNS convection, lower-frequency SASI/convection activity, and a low-frequency memory contribution &
        \cite{mezzacappa2023core} \\

        mesa20 &
        $20\,M_{\odot}$ &
        Rising PNS-frequency track and low-frequency ($\sim50$--$200$ Hz) SASI/convection component &
        \cite{o2018exploring} \\

        mesa20\_\newline pert &
        $20\,M_{\odot}$ &
        Similar structure to mesa20, with an enhanced burst near $\sim600$ Hz produced by accretion of progenitor perturbations &
        \cite{o2018exploring} \\

        He3.5 &
        $3.5\,M_{\odot}$ He star &
        Rising PNS $g$-mode emission at $\sim800$--$1000$ Hz and a late-time GW memory component &
        \cite{powell2019gravitational} \\

        s18 &
        $18\,M_{\odot}$ &
        High-frequency PNS $g$-mode emission at $\sim800$--$1000$ Hz with a memory tail from the anisotropic explosion &
        \cite{powell2019gravitational} \\

        s13 &
        $13\,M_{\odot}$ &
        Relatively weak high-frequency PNS oscillations; late SASI activity produces only limited GW emission &
        \cite{Radice_2019} \\

        s25 &
        $25\,M_{\odot}$ &
        Distinct low-frequency SASI component at $\sim100$--$200$ Hz together with strong high-frequency PNS oscillations &
        \cite{Radice_2019} \\

        NR &
        $40\,M_{\odot}$ &
        Rising PNS-frequency track extending toward the kHz range, low-frequency SASI emission, and abrupt termination at BH formation &
        \cite{Pan_2021} \\

        SR &
        $40\,M_{\odot}$ &
        High-frequency PNS evolution and low-frequency SASI activity, followed by abrupt termination at BH formation &
        \cite{Pan_2021} \\

        m15fr &
        $15\,M_{\odot}$ &
        Low-frequency SASI emission and higher-frequency PNS oscillations, including a characteristic downward frequency drift during shock expansion &
        \cite{m15fr} \\

        35OC-RO-3d &
        35OC &
        Strong GW emission associated with rotation and MHD-driven jet formation in a three-dimensional magnetorotational model &
        \cite{obergaulinger2020magnetorotational} \\

        m39 &
        $39\,M_{\odot}$ He star &
        Strong broadband emission at bounce and early post-bounce times, followed by a rotation-modified high-frequency PNS mode &
        \cite{powell2020three} \\

        m39\_B12 &
        $39\,M_{\odot}$ He star &
        High-amplitude broadband emission, modified high-frequency component, and a small GW memory contribution associated with the bipolar explosion &
        \cite{powell2023three} \\

        s50 &
        $50\,M_{\odot}$ &
        Strong high-frequency burst at $\sim1$--$2.5$ kHz associated with the second collapse, second bounce, and quark-core formation &
        \cite{Kuroda_2022} \\

        \hline
    \end{tabular}
\end{table}

Taken together, the waveform catalog spans a broad range of CCSN gravitational-wave phenomenology. Several models probe neutrino-driven dynamics in which convection, SASI activity, and PNS oscillations generate stochastic emission distributed over both low- and high-frequency bands \cite{andresen2017gravitational,kuroda2016new,Radice_2019}. Other waveforms extend the catalog to rapidly rotating and magnetorotational scenarios, for which rotation, magnetic stresses, and jet formation can substantially modify both the amplitude and spectral evolution of the signal. The NR and SR models further include the transition from a contracting PNS to black-hole formation \cite{Pan_2021}, while the s50 waveform represents the qualitatively distinct case of a second collapse induced by a QCD phase transition \cite{Kuroda_2022}. This diversity produces signals with different durations, characteristic frequencies, amplitudes, and time-frequency evolution rather than variations of a single waveform morphology.

\subsection{Optically Targeted CCSN Searches}
\label{sec:targeted_ccsn_searches}

For CCSNe with an electromagnetic counterpart, external observations can be used to substantially constrain the gravitational-wave search. In an optically targeted analysis, telescope observations provide the source sky position and restrict the search to a limited time interval around the expected core collapse. The selection of suitable targets is therefore guided by three main considerations: the source must be sufficiently nearby for the search to provide astrophysically meaningful constraints; the core-collapse epoch must be localized within a reasonably narrow time interval; and sufficient high-quality detector data must be available to construct a robust search background. In this way, electromagnetic information reduces the spatial and temporal parameter space that must be explored while preserving sensitivity to unmodeled GW burst morphologies \cite{Abbott_2020_O1O2SN,szczepanczyk2024optically}.

A central quantity in this strategy is the OSW, defined as the time interval $[t_1,t_2]$ in which the GW transient associated with the stellar collapse is expected to occur. Its construction represents a compromise between astrophysical coverage and background reduction: a wider interval increases the probability of containing the true core-collapse time, whereas a narrower interval reduces the amount of detector background included in the search and therefore improves the statistical significance that can be assigned to candidate events. Because the exact collapse time is not directly observable in the electromagnetic signal, the OSW must be inferred from the available early-time observations \cite{Gill_2022,szczepanczyk2024optically}. In the early-observation approach described in the targeted-search framework, the end of the interval is taken as the discovery time $t_{\rm disc}$, while the beginning is determined from the last nondetection $t_{\rm Null}$ and a conservative estimate of the delay between core collapse and shock breakout, $\Delta t_{\rm SBO}$:

\begin{equation}
    [t_1,t_2]
    =
    [t_{\rm Null}-\Delta t_{\rm SBO},\,t_{\rm disc}].
\end{equation}

Operationally, previous optically targeted CCSN searches implemented this strategy with coherent WaveBurst, restricting the analysis to the event-specific OSW and evaluating candidate significance against a background constructed from detector data. In the O1--O2 analysis, cWB was applied over a broad frequency range of 16--2048~Hz, and the background was estimated through repeated inter-detector time shifts, from which the false-alarm rate (FAR) and corresponding false-alarm probabilities were determined over the available coincident live time \cite{Abbott_2020_O1O2SN}. The O3 targeted search retained the same general framework of event-specific temporal localization, detector-data availability, and coherent burst reconstruction \cite{szczepanczyk2024optically}. This dependence on coherent detector information and coincident observing time is particularly relevant to the single-interferometer problem considered in the present work and motivates a closer description of the cWB reconstruction framework.

\subsection{coherent WaveBurst Pipeline}
\label{sec:cwb_pipeline}

Within this targeted-search framework, coherent WaveBurst provides a data analysis pipeline designed for the detection and reconstruction of GW transients with minimal assumptions about the signal morphology \cite{DRAGO2021100678}. In contrast to template-based searches that rely on matched filtering with specific signal models, cWB operates as an unmodeled search, identifying bursts of excess energy that are coherent across a network of GW detectors \cite{PhysRevD.93.042004}. This approach is particularly well suited for the search for CCSNe and other burst-like sources whose signals cannot be represented by a single robust family of waveform templates.

Structurally, the operational flow of cWB consists of three main sequential stages: pre-production, production, and post-production \cite{DRAGO2021100678}. In the pre-production stage, the detector strain is conditioned to mitigate persistent spectral artifacts that can contaminate transient searches. The production stage constitutes the core of the analysis, in which the conditioned data are mapped into the time-frequency domain, normalized with respect to the detector noise, and processed to identify excess-power structures that are subsequently reconstructed as candidate events. Finally, during the post-production stage, additional selection and consistency criteria are applied to the reconstructed candidates, producing the event-level trigger information used for downstream analysis.

Specifically, in the production stage, cWB maps the detector strain into a time-frequency (TF) representation using the Wilson--Daubechies--Meyer (WDM) wavelet transform \cite{Necula_2012}. The WDM decomposition provides a multi-resolution pixelization of the TF plane, allowing short-duration transients to appear as localized regions of excess power across different time and frequency scales. The resulting TF coefficients are subsequently normalized relative to the locally estimated detector noise through whitening. cWB then evaluates the energy associated with the TF pixels and retains those exceeding a predefined threshold. Neighboring selected pixels are grouped into sparse TF clusters that concentrate the transient excess power and provide the basis for event reconstruction.

In its standard network formulation, the selected TF pixels are combined through a constrained likelihood analysis that exploits the consistency of the detector responses to a common GW signal \cite{Klimenko_2005,PhysRevD.93.042004}. For detector $k$ and TF pixel $i$, the whitened measurement can be written as

\begin{equation}
    w_k[i]
    =
    n_k[i]
    +
    \xi_k[i],
    \qquad
    \xi_k[i]
    =
    F_{k,+}(\Omega)\,h_{+}[i]
    +
    F_{k,\times}(\Omega)\,h_{\times}[i],
\end{equation}

where $n_k[i]$ denotes the noise contribution, $h_{+}$ and $h_{\times}$ are the two GW polarizations, $\Omega$ denotes the source sky position, and $F_{k,+}$ and $F_{k,\times}$ are the corresponding detector antenna-response factors. The constrained likelihood is constructed from the selected TF pixels and maximized over the unknown waveform degrees of freedom, producing reconstructed events and ranking quantities that favor responses compatible with a common GW transient while suppressing incoherent noise configurations.

The reconstructed cWB events are subsequently represented through a set of event-level summary quantities that characterize properties such as their duration, frequency content, reconstructed strain, signal-to-noise measures, and reconstruction statistics \cite{cwb_pp_parameters}. These quantities form the cWB trigger table that serves as the starting point for the supervised-learning analysis described in Section~\ref{sec:dataset_prep}. The classifier therefore operates on reconstructed event-level parameters rather than directly on the WDM time-frequency maps or spectrograms.

        In its standard configuration, cWB exploits coherent information across multiple interferometers. In this work, however, we operate in a single-detector regime using L1 data under a single-stream duplication, or virtual-copy, strategy \cite{Cavaglia_2020}. This procedure enables the cWB event-reconstruction and ranking framework to be applied in the single-detector context, as adopted in the construction of the trigger dataset used here. Since the duplicated streams originate from the same interferometer, this configuration does not provide independent inter-detector coherence information; rather, it allows the cWB reconstruction infrastructure to be retained while the subsequent classification problem is formulated using single-interferometer event information.

\section{Methodology}
\label{sec:methodology}

\subsection{Dataset Construction}
\label{sec:dataset_construction}

The training dataset was constructed using data from the third observing run (O3). We analyzed the search background with data from the LIGO Livingston detector over the GPS time interval 1240037010–1240691922, which is from 2019 April 23, 06:43:12 UTC to 2019 April 30, 20:38:24 UTC, spanning approximately 7.58 days. After excluding data segments affected by known glitches, the remaining analysis time was 6.06 days. We used the cWB pipeline to identify background triggers arising from detector noise, ranked by the detection statistic $\rho$, an effective correlated SNR used as the cWB ranking statistic. To generate simulated signal triggers, we injected the CCSN waveforms described in Section~\ref{sec:ccsn_waveforms} into the detector data, assuming the sky location of SN~2023ixf, and analyzed the injections using cWB. The resulting triggers represent CCSN signals recovered by the search pipeline. Finally, we randomly selected 50,000 triggers from the background sample and an equal number from the simulated signal sample, yielding a balanced training dataset containing 100,000 triggers.

The dataset constructed through this procedure forms the labeled cWB trigger sample used in the subsequent classification analysis. Each row corresponds to one reconstructed event candidate, while each column represents an associated event-level summary parameter. The binary target label identifies the class assigned to each trigger, with $y=0$ corresponding to glitch-like background triggers and $y=1$ to simulated CCSN signals embedded in detector noise. The injected signal set comprises the 16 three-dimensional CCSN waveform models described in Section~\ref{sec:ccsn_waveforms}, spanning different progenitor properties and emission phenomenologies. This labeled trigger-level representation provides the supervised-learning structure used throughout the classification analysis.

The subsequent application of the trained classifiers is considered in the observational context of SN~2023ixf. The supernova was discovered on 2023 May 19 in the nearby galaxy Messier~101 (M101), during the LVK 15th Engineering Run (ER15), and an adopted distance of $6.7 \pm 0.9$~Mpc was used in the associated gravitational-wave search \cite{Abac_2025}. Its extensive prediscovery and early-time photometric coverage allowed the core-collapse epoch to be constrained through an event-specific on-source window. Following the procedure described in Section~\ref{sec:targeted_ccsn_searches}, early photometric observations and prediscovery nondetections were used to determine the interval, including a conservative allowance for the delay between core collapse and shock breakout. For SN~2023ixf, a maximum on-source duration of five days was adopted.
 
An important feature of the SN~2023ixf observing window is the limited availability of coincident detector data. Although the five-day OSW spans several days of potential GW emission time, the LIGO Hanford and Livingston detectors operated jointly for only $\sim0.8$~day. After the application of data-quality vetoes, the effective coincident analysis time was further reduced to $\sim0.68$~day \cite{Abac_2025}. These figures illustrate that a substantial fraction of the OSW was not available for a standard two-detector coincident analysis. This limited coincident coverage motivates the single-interferometer configuration adopted for the SN~2023ixf inference analysis, in which L1 data are processed using the virtual-copy strategy described in Section~\ref{sec:cwb_pipeline}.

In addition to the labeled dataset used for model development, an independent unlabeled sample of 13{,}006 cWB triggers recovered from L1 data within the five-day SN~2023ixf observing window is used for the subsequent inference analysis. This sample is not included in model training, validation, or testing, and is considered only after the classifiers have been trained and evaluated.

\subsection{Dataset Preparation and Feature Engineering}
\label{sec:dataset_prep}

The raw trigger table also contains bookkeeping and auxiliary fields that are not used as predictive inputs. These variables either identify the event, encode timing information, or store metadata associated with the construction of the trigger sample rather than the reconstructed event properties used by the classifier. We therefore exclude \texttt{"Unnamed: 0"}, \texttt{"time\_H1"}, \texttt{"time\_L1"}, \texttt{"gps"}, \texttt{"type"}, and \texttt{"factor"} from the feature set. The ten retained numerical inputs are \texttt{duration}, \texttt{strain}, \texttt{frequency}, \texttt{low}, \texttt{high}, \texttt{bandwidth}, \texttt{netcc}, \texttt{neted}, \texttt{rho}, and \texttt{snr}, together with the target column \texttt{label}. Table~\ref{tab:cwb_features} summarizes the definitions of the retained quantities according to the cWB trigger-parameter documentation \cite{cwb_pp_parameters}.

\begin{table}[htbp]
    \centering
    \caption{Definitions of the event-level features retained as inputs to the classifier. When cWB defines an array of quantities, we use the \texttt{[0]} component adopted in our trigger exports.}
    \label{tab:cwb_features}
    \small
    \begin{tabular}{@{}p{0.17\linewidth}p{0.77\linewidth}@{}}
        \hline
        \textit{Feature} & \textit{Definition from cWB} \\
        \hline
        \texttt{duration} &
        \texttt{duration[0]}: energy-weighted duration in the time--frequency domain across all resolutions. \\

        \texttt{frequency} &
        \texttt{frequency[0]}: central frequency of the reconstructed waveform. \\

        \texttt{low} &
        \texttt{low[0]}: minimum frequency associated with the time--frequency map pixels. \\

        \texttt{high} &
        \texttt{high[0]}: maximum frequency associated with the time--frequency map pixels. \\

        \texttt{bandwidth} &
        \texttt{bandwidth[0]}: energy-weighted bandwidth in the time--frequency domain. \\

        \texttt{snr} &
        Array of $\mathrm{SNR}^{2}$ values associated with the detector streams. \\

        \texttt{strain} &
        \texttt{strain[0]} $=\sqrt{\sum_{\mathrm{det}} h_{\mathrm{rss,rec}}^{2}}$: reconstructed strain amplitude aggregated over detector streams. \\

        \texttt{rho} &
        Effective correlated SNR used as a ranking statistic; its definition depends on the cWB configuration and network size $K$. \\

        \texttt{netcc} &
        Network correlation coefficient derived from coherent and null energies; its definition depends on the cWB configuration. \\

        \texttt{neted} &
        \texttt{netED[0]}: total network energy disbalance. \\
        \hline
    \end{tabular}
\end{table}

Furthermore, before any split or feature scaling, two feature-specific transformations are applied as a precaution to bring all inputs to comparable orders of magnitude. First, strain is rescaled by a factor $10^{20}$ to avoid working with values at the $10^{-23}$ level. This factor was chosen as a simple order-of-magnitude normalization: an inspection of the raw strain column indicates typical values spanning the $10^{-23}$ to $10^{-20}$ range, so multiplying by $10^{20}$ brings most samples to $\mathcal{O}(10^{-2})$--$\mathcal{O}(1)$ without affecting the relative ordering of events. Second, the cWB \texttt{snr} column is converted to the conventional signal-to-noise ratio by taking its square root, since cWB output corresponds this quantity to $\text{SNR}^2$. The same transformations are applied consistently both during training and later during inference.

\begin{figure}[htbp]
    \centering
    \includegraphics[width=\linewidth]{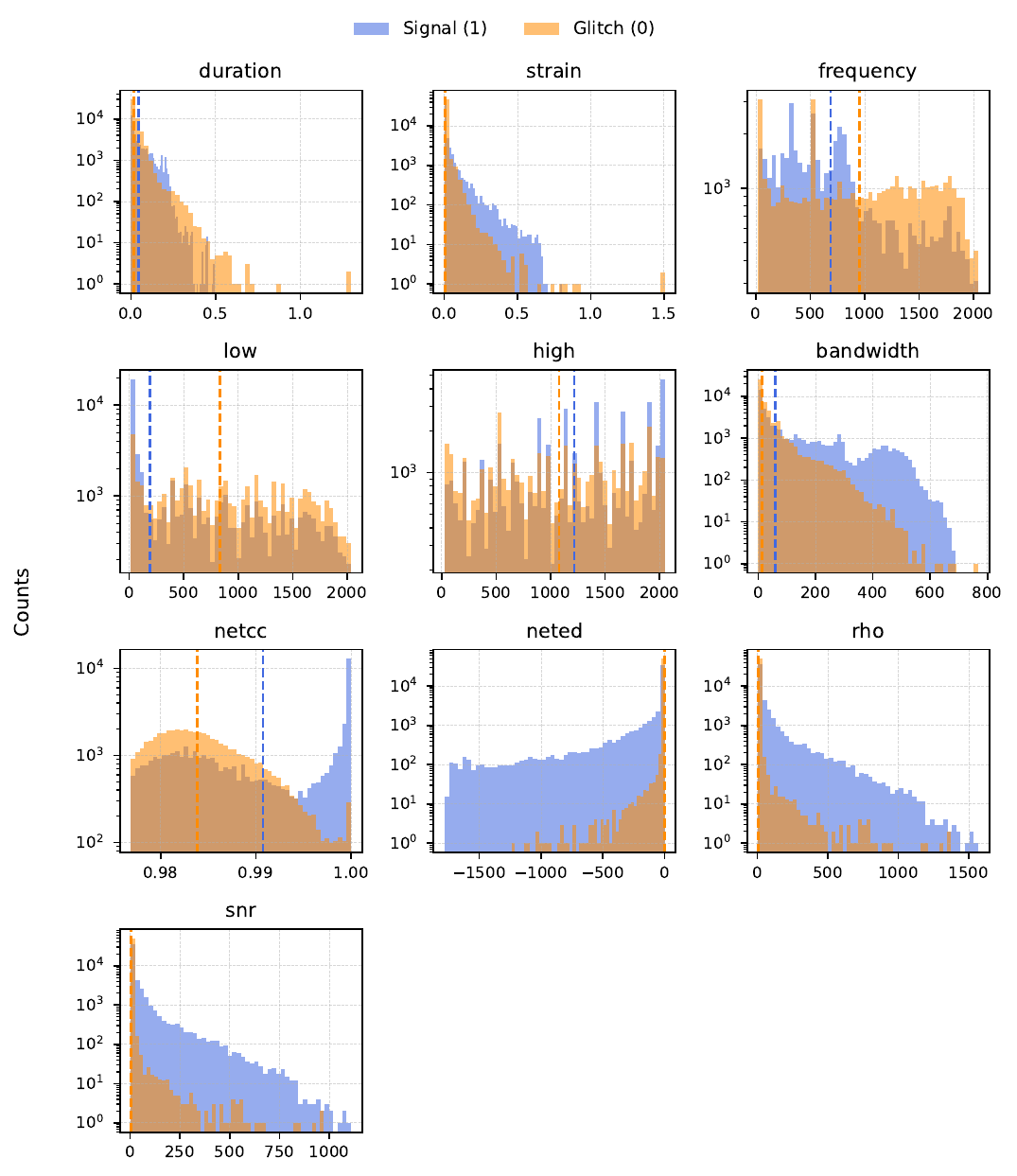}
    \caption{Empirical distributions of the ten cWB features retained as classifier inputs, comprising the full dataset, after the numerical transformations \texttt{strain}$\times10^{20}$ and $\sqrt{\texttt{snr}}$, and before standardization. Histograms are shown for signal ($y=1$) and glitch ($y=0$) triggers, with counts displayed on a logarithmic scale. Dashed vertical lines indicate the median of each class.}
    \label{fig:feature_distributions}
\end{figure}

To characterize the input feature space and the degree of overlap between the two classes, Figure~\ref{fig:feature_distributions} shows the empirical distributions of the ten retained features after applying the \texttt{strain}$\times10^{20}$ rescaling and the $\sqrt{\texttt{snr}}$ transformation. Importantly, these distributions are shown before standardization, so that the transformed feature scales remain directly visible.

\begin{figure}[htbp]
    \centering
    \begin{minipage}{0.49\linewidth}
        \centering
        \includegraphics[width=\linewidth]{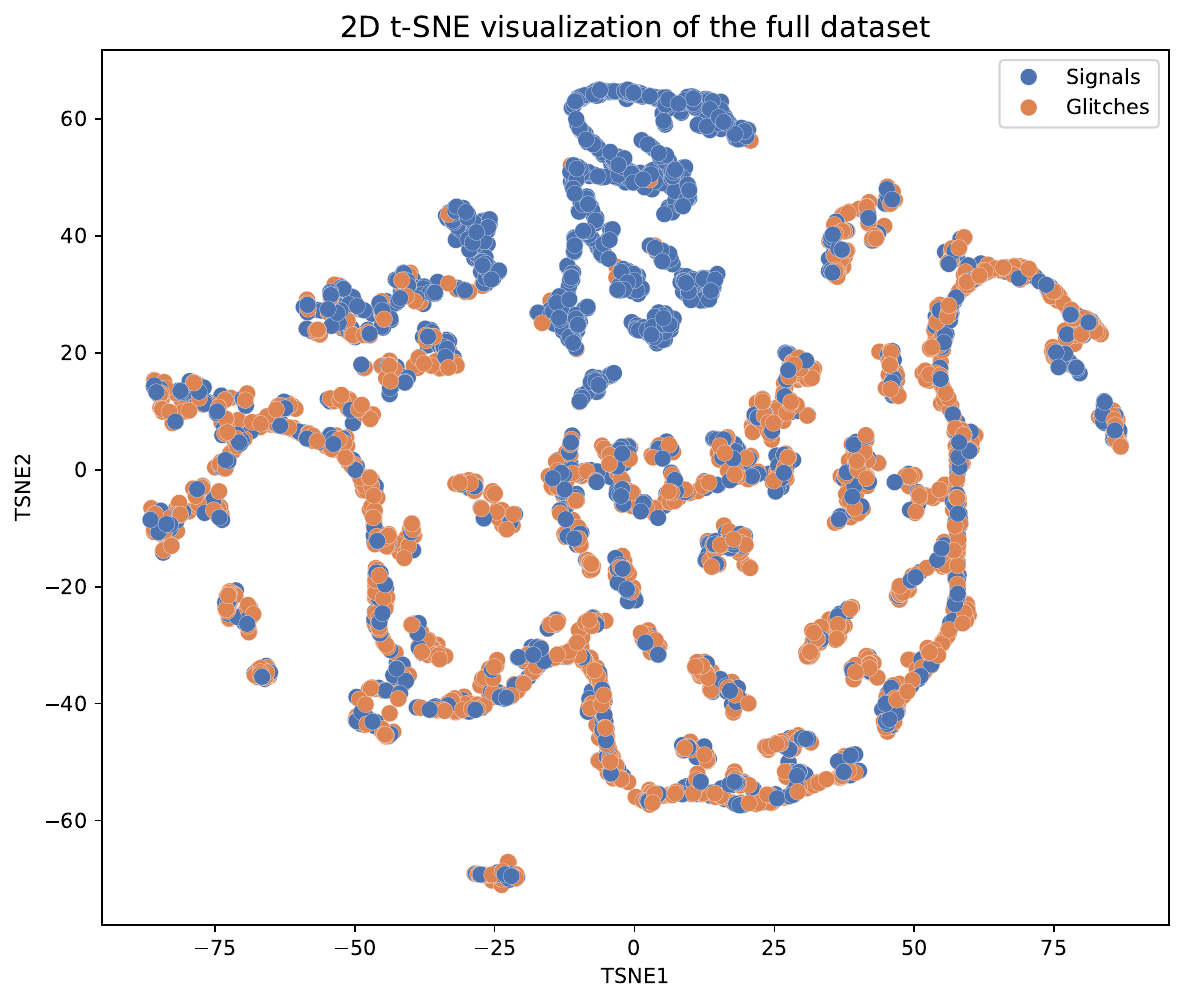}
    \end{minipage}
    \begin{minipage}{0.49\linewidth}
        \centering
        \includegraphics[width=\linewidth]{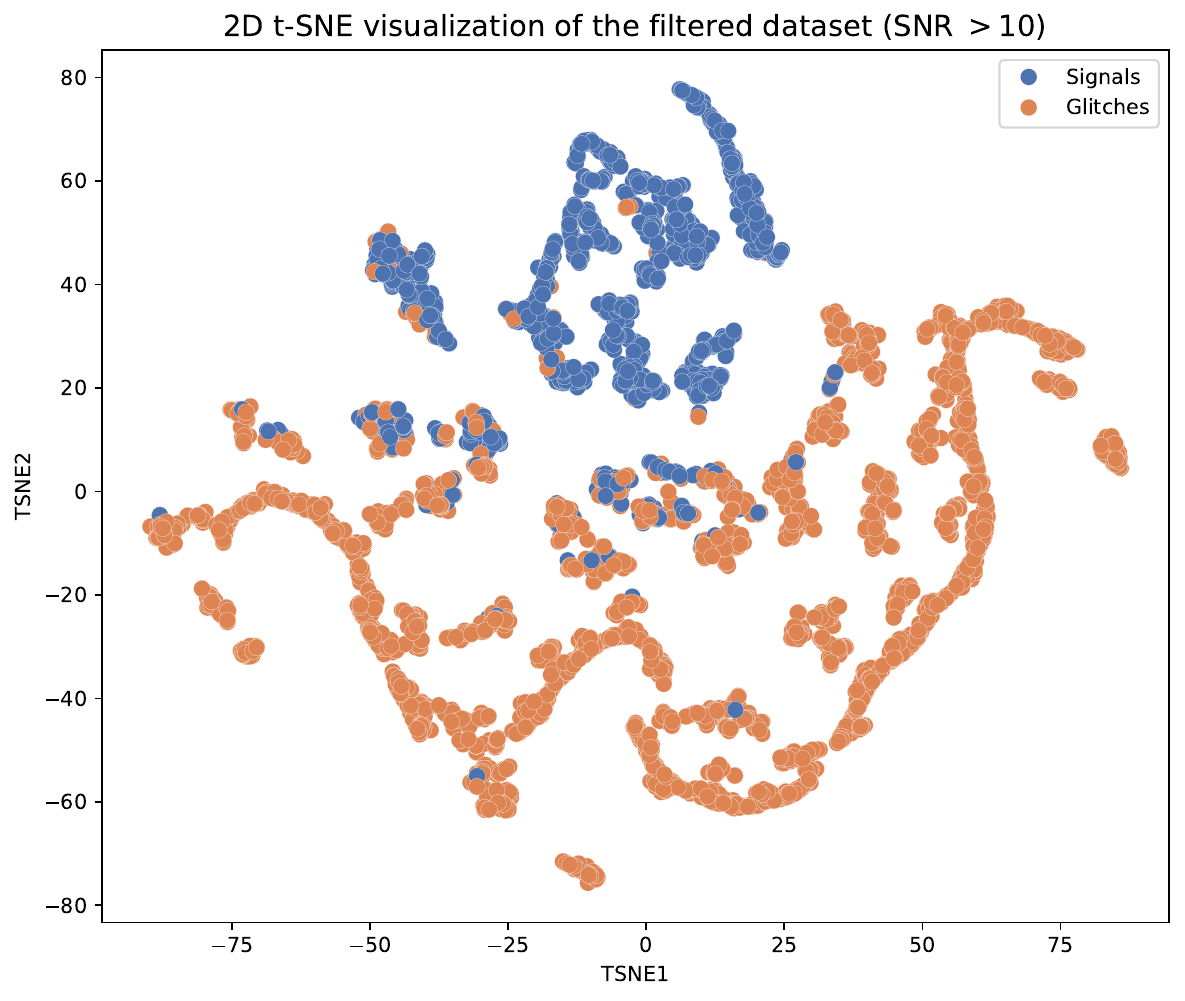}
    \end{minipage}
    \caption{Two-dimensional t-SNE visualization of the cWB trigger dataset, with blue color denoting signal class and orange color denoting glitch class. Left: full labeled dataset. Right: dataset obtained after restricting the signal class to events with $\mathrm{SNR}>10$, while retaining the complete glitch population. The filtered dataset exhibits a visibly reduced overlap between the two classes in the embedded space. The t-SNE representation is used here only as a qualitative visualization of the feature-space structure and not as a quantitative separability metric.}
    \label{fig:tsne_snr_filtering}
\end{figure}

As an additional qualitative diagnostic of the feature space, we applied t-distributed stochastic neighbor embedding (t-SNE) to obtain a two-dimensional representation of the trigger dataset \cite{vanDerMaaten_Hinton_2008}. Figure~\ref{fig:tsne_snr_filtering} compares the projection of the full labeled dataset with that obtained after restricting the signal class to events with $\mathrm{SNR}>10$. In the full dataset, signal and glitch triggers exhibit substantial overlap across several regions of the embedded space. After the SNR filtering, the overlap is visibly reduced and the two populations become more clearly segregated in the two-dimensional representation. Because t-SNE is a nonlinear dimensionality-reduction method intended primarily for visualization, this result should be interpreted as a qualitative diagnostic rather than as a quantitative measure of class separability. Nevertheless, it provides additional motivation for investigating the effect of SNR-based filtering on the subsequent classification task.

Starting from this parent dataset, we investigate the impact of weak signal events on class separability. Exploratory training using the full dataset showed limited classification performance, even after exploring a broad range of model configurations, including hyperparameter adjustments such as learning rate and batch size, preprocessing and normalization choices such as feature scaling, and architectural variations such as network width, depth, activation functions, and batch normalization.

To investigate whether either class was disproportionately contributing to the limited classification performance, we conducted preliminary empirical tests by progressively removing subsets of triggers from each class independently, without applying any selection criterion based on their physical or reconstructed properties. Initially, subsets of several thousand glitch triggers were removed based on their dataset indices, with no appreciable improvement in classification performance. In contrast, progressively reducing the signal population led to noticeable improvements in the model's classification performance. This observation motivated the hypothesis that weak simulated signals could exhibit substantial overlap with low-SNR glitches in the reconstructed feature space, making their distinction particularly challenging.

This motivated a controlled filtering of the signal class based on SNR, aiming to maximize classification accuracy while preserving a sufficiently large signal population. Preliminary experiments with SNR thresholds below 8 showed limited classification performance, motivating the adoption of 8 as the initial threshold. Specifically, we selected three consecutive SNR thresholds of 8, 9, and 10 to investigate whether progressively removing weaker signal triggers could further improve classification accuracy, while keeping the complete set of glitches. The upper threshold of 10 was adopted as a practical compromise between classification performance and signal retention, since more restrictive SNR cuts would further reduce the population of simulated signals. These cuts therefore define three training configurations derived from the same parent dataset and intentionally introduce different degrees of class imbalance. The resulting class counts are reported in Table~\ref{tab:dataset_counts}.

\begin{table}[htbp]
    \centering
    \caption{Number of triggers in each class for the full dataset and the three SNR-filtered training configurations. The SNR cuts are applied only to the signal class, while the glitch population is kept fixed at 50,000 triggers.}
    \label{tab:dataset_counts}
    \small
    \setlength{\tabcolsep}{8pt}
    \renewcommand{\arraystretch}{1.10}
    \begin{tabular}{lccc}
        \hline
        \textit{Training configuration} &
        \textit{Glitches ($0$)} &
        \textit{Signals ($1$)} &
        \textit{Total} \\
        \hline
        Full dataset     & 50{,}000 & 50{,}000 & 100{,}000 \\
        $\mathrm{SNR}>8$  & 50{,}000 & 23{,}403 & 73{,}403 \\
        $\mathrm{SNR}>9$  & 50{,}000 & 22{,}066 & 72{,}066 \\
        $\mathrm{SNR}>10$ & 50{,}000 & 21{,}158 & 71{,}158 \\
        \hline
    \end{tabular}
\end{table}

For each SNR-filtered configuration, the samples are partitioned into training, validation, and test subsets using stratified random splitting with shuffling enabled and \texttt{random\_state=42}. First, 80\% of the samples are allocated to the training subset and the remaining 20\% to a temporary subset. The temporary subset is then divided into 40\% validation and 60\% test samples, yielding final proportions of 80\%, 8\%, and 12\% for training, validation, and testing, respectively.

The input features are subsequently standardized using \texttt{StandardScaler}, which centers each feature by its mean and scales it to unit variance \cite{sklearn_preprocessing}. To prevent information leakage, the scaling parameters are estimated exclusively from the training subset: \texttt{fit\_transform} is applied to the training data, whereas the validation and test subsets are processed using \texttt{transform} with the same parameters learned from the training sample.

\subsection{Multi-Layer Perceptron Architecture}
\label{sec:mlp_architecture}

In the context of supervised classification, a Multi-Layer Perceptron (MLP) provides a natural architecture for the present problem because the classifier inputs are tabular, trigger-level quantities rather than spatially or sequentially structured data such as spectrograms or long time series. Fully connected layers therefore provide a direct way to learn nonlinear decision boundaries in the cWB feature space without requiring architectures specifically designed for image or sequence processing \cite{popescu2009multilayer}. An MLP consists of an input layer, one or more hidden layers, and an output layer, with the dimensionality of the input layer determined by the number of features supplied to the network.

The architecture adopted in this work receives the ten standardized event-level features described in Section~\ref{sec:dataset_prep} and consists of three fully connected hidden layers containing 64, 32, and 16 neurons, respectively, followed by a single-neuron output layer. The complete network can therefore be represented as

\begin{equation}
    10 \rightarrow 64 \rightarrow 32 \rightarrow 16 \rightarrow 1.
\end{equation}

The same architecture is used independently for the three SNR-filtered configurations, ${\rm SNR}>8$, ${\rm SNR}>9$, and ${\rm SNR}>10$, so that differences in performance arise from the corresponding training samples rather than changes in network layout.

Each hidden layer uses the Rectified Linear Unit (ReLU) activation function. If $z$ denotes the affine pre-activation of a neuron, ReLU is defined as

\begin{equation}
    {\rm ReLU}(z)=
    \begin{cases}
        z, & z>0,\\
        0, & z\leq0.
    \end{cases}
\end{equation}

This nonlinear transformation allows the fully connected network to represent nonlinear relations among the cWB trigger features while remaining computationally simple \cite{aggarwal2018nndl}.

The output layer contains a single neuron with the logistic sigmoid activation,

\begin{equation}
    \hat{y}
    =
    \sigma(z)
    =
    \frac{1}{1+e^{-z}},
\end{equation}
which maps the final network logit $z$ to the interval $(0,1)$ \cite{aggarwal2018nndl}. In this work, $\hat{y}$ is interpreted as a continuous \emph{signal-likeness score}: values closer to unity indicate that the trigger is more signal-like according to the learned decision function, whereas values closer to zero indicate a more glitch-like event. No additional probability-calibration procedure is applied to this output.

\subsection{Training Protocol}
\label{sec:training_protocol}

Given the binary nature of the classification task and the sigmoid output, model training is performed by minimizing the binary cross-entropy (BCE) loss \cite{sklearn_logloss}. For a single sample, the loss is defined as

\begin{equation}
    \mathcal{L}_{\rm BCE}(y,\hat{y})
    =
    -\left[
    y\log(\hat{y})
    +
    (1-y)\log(1-\hat{y})
    \right],
    \label{eq:bce}
\end{equation}

where $y\in\{0,1\}$ denotes the true class label and $\hat{y}\in(0,1)$ is the continuous signal-likeness score returned by the network. Training seeks model parameters that minimize the average BCE over the samples processed during optimization.

The gradients of the loss with respect to the trainable network parameters are computed through backpropagation, and parameter updates are performed using the Adam optimizer \cite{kingma2014adam}. Adam combines momentum-like updates with adaptive parameter-specific step sizes based on running estimates of the first and second moments of the gradients. An initial learning rate of $\eta = 10^{-3}$ is adopted for all training configurations.

Independent models are trained for the three filtered datasets defined in Section~\ref{sec:dataset_prep}, corresponding to ${\rm SNR}>8$, ${\rm SNR}>9$, and ${\rm SNR}>10$. The network architecture and optimization settings are held fixed across these configurations, while only the signal population changes as a consequence of the corresponding SNR threshold. Training is performed with a batch size of 256 and a maximum of 150 epochs.

During optimization, the BCE loss and standard binary-classification metrics (accuracy, precision, recall, and ROC-AUC) are monitored for both the training and validation subsets \cite{rainio2024evaluation,miao_precisionrecall_2022}. These quantities are used to track convergence and to diagnose differences between training and validation behavior. Their role in the final evaluation of the held-out test set is discussed in Section~\ref{sec:results}.

To avoid unnecessary optimization after convergence and to adapt the step size when improvement stalls, two Keras callbacks are employed \cite{keras_callbacks}. \texttt{EarlyStopping} monitors the validation loss and terminates training when no improvement is observed for 10 consecutive epochs (\texttt{patience=10}), restoring the model weights corresponding to the minimum validation loss. In parallel, \texttt{ReduceLROnPlateau} monitors the same quantity and reduces the learning rate by a factor of $0.2$ after 5 epochs without improvement (\texttt{patience=5}), subject to a minimum learning rate of $10^{-6}$. The shorter patience adopted for the learning-rate scheduler allows the optimizer to explore a smaller step size before the early-stopping condition is reached.

Whenever a hard class assignment is required, the continuous network output is converted into a binary prediction using the fixed threshold

\begin{equation}
    \hat{y}_{\rm class}
    =
    \begin{cases}
        1, & \hat{y}\geq0.5,\\
        0, & \hat{y}<0.5.
    \end{cases}
    \label{eq:decision_threshold}
\end{equation}

Thus, triggers with $\hat{y}\geq0.5$ are classified as signal-like, whereas those with $\hat{y}<0.5$ are classified as glitch-like. The same decision rule is used consistently in the test-set evaluation reported in Section~\ref{sec:results}.

\section{Model Performance and Application}
\label{sec:results}

\subsection{Model Performance Across SNR Thresholds}
\label{sec:model_performance}

\begin{figure}[htbp]
    \centering
    \includegraphics[width=\linewidth]{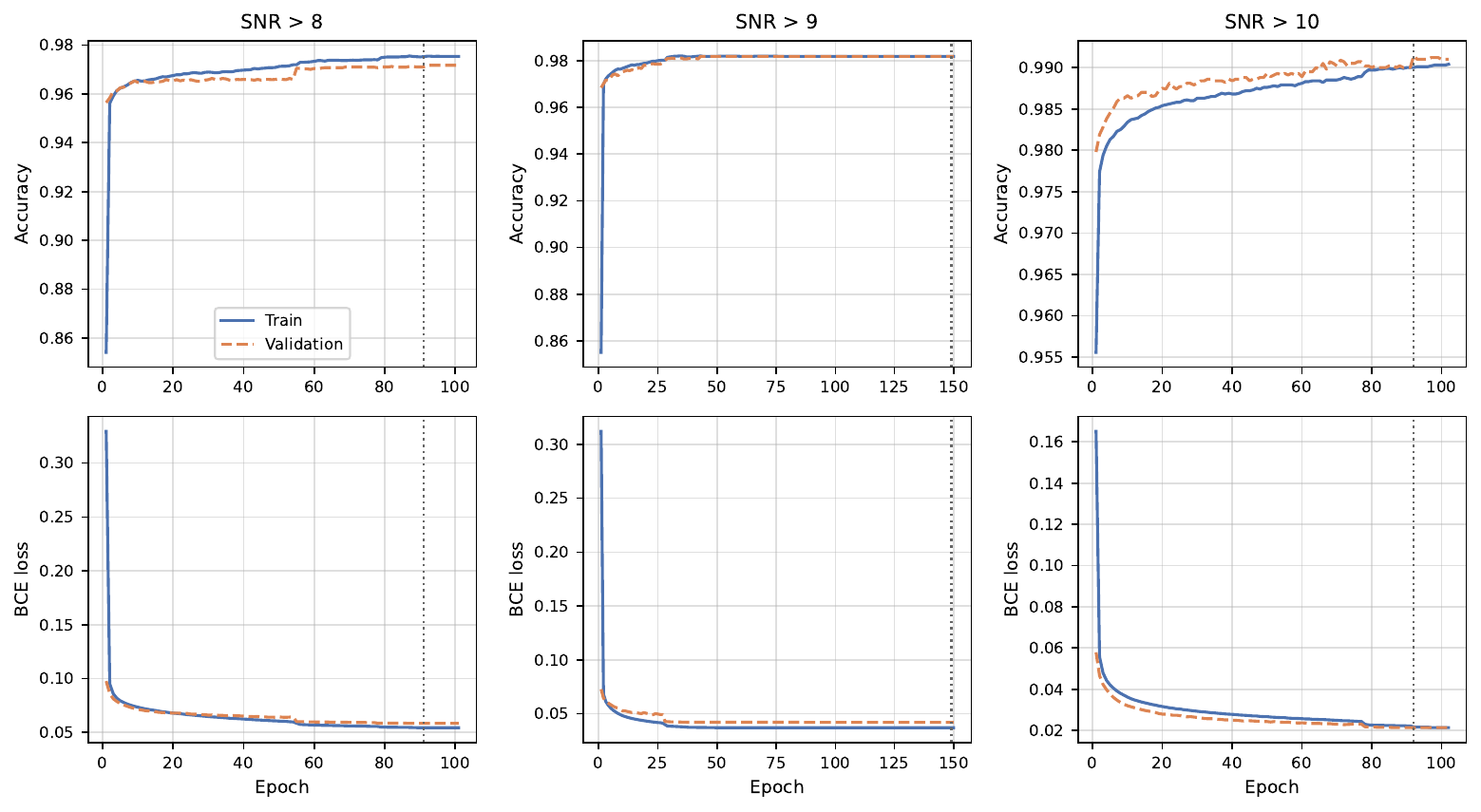}
    \caption{Learning curves for the three SNR thresholds. Top: accuracy. Bottom: binary cross-entropy loss. Solid and dashed lines represent training and validation, respectively. Vertical dotted lines mark the epoch of minimum validation loss.}
    \label{fig:learning_curves}
\end{figure}

To assess training stability and identify possible signs of overfitting, we examine the evolution of the binary cross-entropy loss and monitored classification metrics for the training and validation subsets. Figure~\ref{fig:learning_curves} shows the learning curves for the three independently trained configurations, corresponding to ${\rm SNR}>8$, ${\rm SNR}>9$, and ${\rm SNR}>10$. Across the three cases, the validation curves closely follow the corresponding training curves, with no sustained divergence, indicating stable convergence and no clear evidence of substantial overfitting under the adopted training protocol.

The configurations trained after stronger SNR cuts reach progressively higher validation accuracy and lower validation loss. This behavior is consistent with the construction of the datasets themselves: increasing the SNR threshold removes weaker simulated signals from the positive class and therefore reduces the overlap between signal-like and glitch-like events in the retained feature space. Consequently, the comparison across thresholds should be interpreted as a study of classification performance in progressively more restrictive signal regimes, and the impact of the presence of low SNR glitches in the search background, rather than as a direct comparison of different models evaluated on an identical positive-class population.

Quantitative performance is evaluated on the held-out test subset corresponding to each SNR-filtered configuration. These samples are not used during optimization or callback monitoring. Using the fixed decision threshold $\hat{y}=0.5$ defined in Section~\ref{sec:training_protocol}, Table~\ref{tab:test_performance} summarizes the resulting accuracy, precision, recall, and $F_1$-score, with precision, recall, and $F_1$ reported for the positive class ($y=1$).

\begin{table}[htbp]
    \centering
    \caption{Test-set performance summary for the three SNR-threshold models.}
    \label{tab:test_performance}
    \small
\setlength{\tabcolsep}{8pt}
\renewcommand{\arraystretch}{1.10}
\begin{tabular}{lccccc}
        \hline
        \textit{Model} &
        \textit{$N_{\rm test}$} &
        \textit{Accuracy} &
        \textit{Precision} &
        \textit{Recall} &
        \textit{$F_1$} \\
        \hline
        $\mathrm{SNR}>8$  & 8{,}809 & 0.97 & 0.96 & 0.95 & 0.95 \\
        $\mathrm{SNR}>9$  & 8{,}649 & 0.98 & 0.97 & 0.97 & 0.97 \\
        $\mathrm{SNR}>10$ & 8{,}540 & 0.99 & 0.97 & 0.98 & 0.98 \\
        \hline
    \end{tabular}
\end{table}

Within these progressively restricted signal populations, the reported metrics improve as the SNR threshold is increased. Accuracy rises from $0.97$ for the ${\rm SNR}>8$ configuration to $0.99$ for ${\rm SNR}>10$, while recall increases from $0.95$ to $0.98$ and the $F_1$-score from $0.95$ to $0.98$. Precision remains comparatively stable, increasing from $0.96$ to $0.97$. These trends are consistent with the reduction of signal--glitch overlap produced by removing weaker injections from the positive class. They should therefore be interpreted as characterizing classifier performance in the corresponding SNR-restricted regimes, rather than as evidence that the models were compared on an identical test population.

\begin{figure}[htbp]
    \centering
    \includegraphics[width=\linewidth]{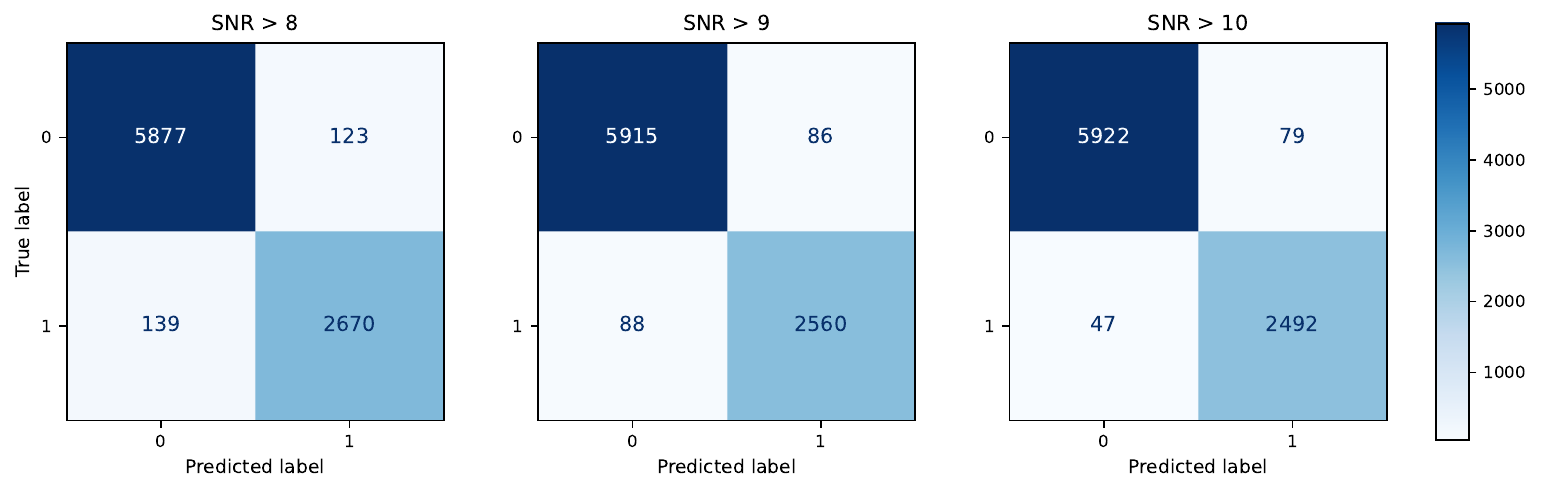}
    \caption{Confusion matrices computed on the held-out test split using the fixed decision threshold $\hat{y}=0.5$. From left to right: models trained with signal-class filtering SNR $>8$, SNR $>9$, and SNR $>10$.}
    \label{fig:confusion_matrices}
\end{figure}

The corresponding confusion matrices are shown in Figure~\ref{fig:confusion_matrices}. In all three configurations, the diagonal elements dominate, indicating that most held-out samples are assigned to their correct class. The number of false negatives decreases from 139 in the ${\rm SNR}>8$ test set to 47 in the ${\rm SNR}>10$ test set, while the corresponding false-positive counts are 123 and 79. This behavior is consistent with the aggregate metrics and with the increased class separability obtained after restricting the positive class to stronger injections. Because the three test subsets are drawn from different SNR-filtered populations, however, the absolute error counts should not be interpreted as a controlled comparison on an identical set of events.

In addition to the hard-label metrics reported above, we evaluate the classifier performance over the full range of possible decision thresholds through the receiver operating characteristic (ROC) curve. For a given threshold $t$ applied to the continuous model output $\hat{y}$, the true-positive rate (TPR) and false-positive rate (FPR) are defined as

\begin{equation}
    \mathrm{TPR} = \frac{TP}{TP+FN},
\end{equation}

and

\begin{equation}
    \mathrm{FPR} = \frac{FP}{FP+TN},
\end{equation}
respectively. The ROC curve is obtained by varying $t$ over the continuous classifier scores and evaluating the corresponding $(\mathrm{FPR},\mathrm{TPR})$ pairs. Unlike the fixed-threshold metrics reported in Table~\ref{tab:test_performance}, the ROC curve therefore characterizes the trade-off between signal recovery and background misclassification over the full range of operating points. The dashed diagonal corresponds to random-classifier performance, for which $\mathrm{TPR}=\mathrm{FPR}$, while an ideal classifier approaches the upper-left corner of the ROC plane, with $\mathrm{TPR}\rightarrow1$ and $\mathrm{FPR}\rightarrow0$. The area under the ROC curve (AUC) provides a threshold-independent scalar measure of class separability \cite{rainio2024evaluation}. 

\begin{figure}[htbp]
    \centering
    \includegraphics[width=\linewidth]{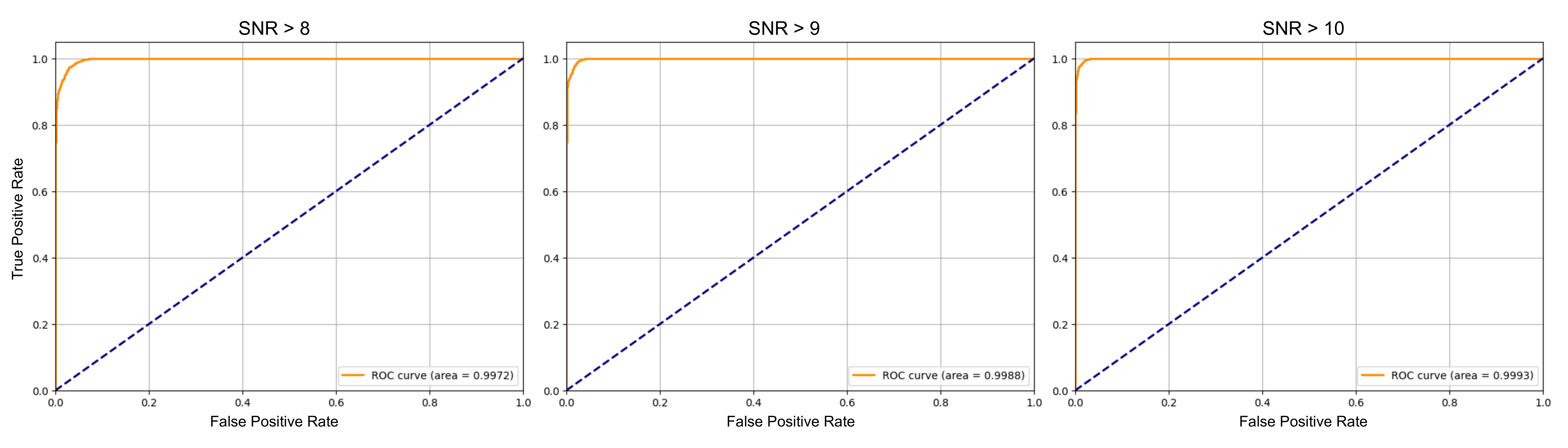}
    \caption{ROC curves computed on the held-out test split for the three SNR-threshold models. From left to right: models trained with signal-class filtering SNR $>8$, SNR $>9$, and SNR $>10$. The dashed diagonal indicates random-classifier performance, and the AUC value is shown in each panel.}
    \label{fig:roc_curves}
\end{figure}

Figure~\ref{fig:roc_curves} shows the ROC curves obtained on the held-out test split for the three SNR-threshold configurations. In all cases, the curves rise steeply toward the upper-left corner, indicating high true-positive rates at low false-positive rates over a broad range of decision thresholds. The corresponding AUC values are close to unity: 0.9972 for SNR $>8$, 0.9988 for SNR $>9$, and 0.9993 for SNR $>10$. The progressive increase in AUC with the SNR threshold is consistent with the improved class separability observed in the confusion matrices and test-set metrics.

\subsection{Application to SN 2023ixf}
\label{sec:sn2023ixf_followup}

Each trained classifier was then applied in inference mode to an unlabeled set of 13,006 cWB triggers reconstructed from real L1 data within the five-day observing window associated with the SN~2023ixf search. The trigger table contains the same event-level quantities used in the training dataset. Before inference, the same deterministic feature transformations described in Section~\ref{sec:dataset_prep} are applied, and each trigger is standardized using the scaler fitted to the corresponding training subset.

For each event, the MLP produces a continuous signal-likeness score together with the hard classification defined by the threshold $\hat{y}=0.5$. In the analysis files, these quantities are stored in columns named \texttt{probability} and \texttt{classification}, respectively; however, the former is treated here as a classifier score rather than as a calibrated posterior probability.

\begin{table}[htbp]
    \centering
    \caption{SN~2023ixf follow-up trigger classifications.}
    \label{tab:sn2023ixf}
    \small
\setlength{\tabcolsep}{8pt}
\renewcommand{\arraystretch}{1.10}
\begin{tabular}{lcc}
        \hline
        \textit{Model} &
        \textit{$N_{\rm total}$} &
        \textit{$N(\mathrm{classification}=1)$} \\
        \hline
        $\mathrm{SNR}>8$  & 13{,}006 & 245 \\
        $\mathrm{SNR}>9$  & 13{,}006 & 145 \\
        $\mathrm{SNR}>10$ & 13{,}006 & 85 \\
        \hline
    \end{tabular}
\end{table}


Table~\ref{tab:sn2023ixf} summarizes the number of triggers classified as signal-like by each model. The number of flagged events decreases from 245 for the ${\rm SNR}>8$ classifier to 145 for ${\rm SNR}>9$ and 85 for ${\rm SNR}>10$. This trend is consistent with increasingly selective decision functions obtained when the training signal population is restricted to stronger injections.

Crucially, the SN~2023ixf trigger set is unlabeled. These events therefore cannot be interpreted as confirmed GW signals, nor can the reported counts be used to estimate the classifier accuracy, recall, or false-positive rate on real SN~2023ixf data. Instead, this application demonstrates an end-to-end inference and triage workflow in which a trained single-interferometer classifier reduces the number of cWB triggers requiring subsequent candidate-level inspection.

\subsection{Effect of the MLP Veto on the False Alarm Rate}
\label{sec:far}

As a search-oriented complement to the standard classification metrics reported above, we inspect the cWB FAR as a function of the ranking statistic $\rho$ for the $\text{SNR} > 10$ model. For a given threshold in $\rho$, the FAR quantifies how frequently noise-only triggers with ranking statistic greater than or equal to that value are expected to occur \cite{zheng2021needle}. Therefore, lower FAR values at fixed $\rho$ indicate a reduced residual background. Since the three threshold-specific classifiers ($\text{SNR} > 8$, $\text{SNR} > 9$, and $\text{SNR} > 10$) yield qualitatively similar FAR--$\rho$ trends, we show here only the $\text{SNR} > 10$ case, which exhibits the clearest visual separation between the pre-veto and post-veto curves.

\begin{figure}[htbp]
    \centering
    \includegraphics[width=.60\linewidth]{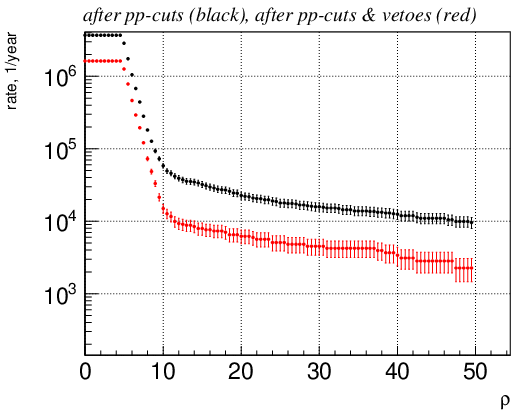}
    \caption{FAR as a function of the cWB ranking statistic $\rho$ for the SNR $>10$ model. The pre-veto curve corresponds to the background after the standard cWB post-production cuts, while the post-veto curve shows the residual background after application of the MLP classifier.}
    \label{fig:far_rho_snr10}
\end{figure}

To explicitly demonstrate this behavior, Figure~\ref{fig:far_rho_snr10} compares the background estimated after the standard post-production cuts alone and after the additional application of the MLP veto. Over most of the displayed $\rho$ range, the post-veto curve lies systematically below the pre-veto one, indicating that the classifier suppresses a fraction of the residual glitch background in the cWB ranking space. In practical terms, this downward shift indicates that triggers with a given ranking statistic occur less frequently in the residual noise background after the veto is applied. Thus, beyond improving the standard test-set metrics, the SNR $>10$ model also produces a lower background rate in the search-oriented FAR diagnostic.

\section{Computational Efficiency and Runtime Performance}
\label{sec:computational_efficiency}

To contextualize the computational requirements of the proposed approach and support reproducibility, we report both an empirical runtime benchmark and an order-of-magnitude analytical estimate of the computational cost for the SNR $>8$ configuration, which contains the largest training set. The runtime measurement corresponds to an independent training realization using the same network architecture and training configuration adopted in this work, executed in Google Colab with CPU-only processing (no GPU acceleration). Therefore, it is used here as a representative benchmark of the computational cost rather than as the specific training realization employed in the performance analysis presented above.

Empirically, for the SNR $>8$ dataset with $N_{\rm train}=58{,}722$ samples and batch size $B=256$, the benchmark run was terminated by early stopping after 88 epochs, with the minimum validation loss occurring at epoch 78. The total wall-clock training time was 102~s, corresponding to an average of approximately 1.16~s per epoch under this CPU-only environment.

For comparison, \citet{iess2020core} developed single-detector CCSN classification pipelines based on one- and two-dimensional convolutional neural networks operating on time-series and time-frequency representations, respectively. Their networks were trained using an NVIDIA Tesla K40 GPU, with reported binary-classification training times of approximately 20--30 minutes, depending on the adopted CNN architecture. In contrast, the independent MLP benchmark considered here required 102~s in a CPU-only environment. These values should not be interpreted as a direct performance benchmark, since the two approaches differ substantially in network architecture, input representation, preprocessing, dataset construction, and hardware. Nevertheless, the comparison illustrates the relatively low computational requirements of operating directly on cWB trigger-level summary features rather than on high-dimensional time-series or time-frequency inputs.

Analytically, the dominant arithmetic cost of a multilayer perceptron arises from the matrix operations performed in the fully connected layers during the forward and backward passes \cite{Goodfellow2016,Asperti2022}. For the architecture $10 \rightarrow 64 \rightarrow 32 \rightarrow 16 \rightarrow 1$, we estimate the leading-order training cost per sample as

\begin{equation}
    \mathrm{FLOPs}_{\rm train}
    \approx
    6\sum_{\ell} n_{\ell-1}n_{\ell},
\end{equation}

where $n_{\ell-1}$ and $n_{\ell}$ denote the input and output widths of layer $\ell$, respectively. The prefactor provides an order-of-magnitude approximation that accounts for the matrix operations associated with the forward pass and backpropagation, while neglecting lower-order contributions such as bias additions and activation-function evaluations.

For the adopted architecture,

\begin{equation}
    \sum_{\ell} n_{\ell-1}n_{\ell}
    =
    (10\times64)+(64\times32)+(32\times16)+(16\times1)
    =
    3216,
\end{equation}

which yields approximately $1.93\times10^{4}$ FLOPs per training sample. For $N_{\rm train}=58{,}722$ samples, this corresponds to approximately $1.13\times10^{9}$ FLOPs per epoch.

For the 88 epochs executed in the benchmark run, the total training cost is therefore estimated as

\begin{equation}
    \mathrm{FLOPs}_{\rm total}
    \approx
    88 \times 1.13\times10^{9}
    \approx
    9.9\times10^{10}.
\end{equation}

Combined with the measured wall-clock time of 102~s, this corresponds to an effective throughput of approximately $0.97$~GFLOP/s under the FLOP-counting approximation adopted above. This value should not be interpreted as a hardware-level performance benchmark, since the analytical estimate considers primarily the dominant dense-layer operations, whereas the measured runtime also includes framework overhead, memory access, optimizer operations, and other computations not explicitly included in the FLOP estimate. The reported values are therefore intended only as representative order-of-magnitude estimates of the computational requirements of the adopted MLP configuration.

\begin{table}[htbp]
    \centering
    \caption{Computational-cost summary for the independent SNR $>8$ benchmark run executed in a CPU-only Google Colab environment.}
    \label{tab:computational_cost}
    \small
    \setlength{\tabcolsep}{8pt}
    \renewcommand{\arraystretch}{1.10}
    \begin{tabular}{lc}
        \hline
        \textit{Quantity} & \textit{Value} \\
        \hline
        Architecture & $10 \rightarrow 64 \rightarrow 32 \rightarrow 16 \rightarrow 1$ \\
        Train/val/test sizes & 58{,}722 / 5{,}872 / 8{,}809 \\
        Batch size ($B$) & 256 \\
        Executed epochs (best epoch) & 88 (78) \\
        Total training time & 102~s \\
        Mean time per epoch & 1.16~s \\
        Estimated FLOPs per epoch & $1.13\times10^{9}$ \\
        Estimated total FLOPs & $9.9\times10^{10}$ \\
        Effective throughput & $0.97$~GFLOP/s \\
        \hline
    \end{tabular}
\end{table}

\section{Conclusions and Future Perspectives}
\label{sec:conclusions}

CCSN burst searches face a coupled challenge: the expected GW signals are weak and only partially predictable, while non-Gaussian noise transients contribute substantially to the search background. This difficulty is amplified during single-interferometer operation, when coincidence and inter-detector coherence tests are unavailable. Within this regime, the present work investigated the performance of a compact MLP applied to cWB trigger-level parameters and its use as a classification and triage stage for targeted CCSN follow-up.

The results demonstrate the feasibility of this approach within the dataset and analysis protocol considered here. Using cWB-reconstructed events represented by trigger-level summary features, the MLP classifiers achieved test-set $F_1$-scores ranging from 0.95 to 0.98 and ROC-AUC values from 0.9972 to 0.9993 across the three SNR-filtered configurations. Performance improved as progressively weaker simulated signals were removed from the positive class, consistent with reduced overlap between the signal and glitch populations. This trend should be interpreted as a comparison between increasingly restricted signal regimes rather than as evidence of intrinsically superior performance on an identical signal population.

From an applied perspective, the analysis of SN~2023ixf provides a concrete example of how the proposed framework can be deployed under realistic single-interferometer conditions. Applied to 13{,}006 unlabeled L1 cWB triggers from the five-day observing window, the classifiers identified 245, 145, and 85 events as signal-like for the ${\rm SNR}>8$, ${\rm SNR}>9$, and ${\rm SNR}>10$ configurations, respectively. These events cannot be interpreted as confirmed GW signals or used to estimate classification performance on real CCSN signals; rather, the exercise demonstrates the use of the network as a trigger-level triage stage. The FAR diagnostic further indicates that, for the displayed ${\rm SNR}>10$ configuration, application of the MLP veto reduces the residual glitch-background rate over most of the investigated cWB ranking-statistic range.

The background reduction obtained in this work is more modest than that reported by \citet{Cavaglia_2020}, who employed Genetic Programming (GP) as a follow-up classification stage for single-interferometer cWB searches. By biasing their training dataset towards high-SNR triggers, the authors achieved a reduction of more than one order of magnitude in the high-SNR tail of the search background. Although both approaches operate on cWB trigger-level features, differences in observing periods, detector noise populations, waveform catalogs, feature sets, and training strategies prevent a direct quantitative comparison of their performance. Nevertheless, the GP results motivate further investigation of training strategies specifically targeting louder background triggers, which could potentially improve the effectiveness of the MLP veto in reducing the FAR.

The scope of these conclusions is nevertheless limited by the construction of the labeled dataset. The signal class is simulation-driven and therefore reflects the waveform families and injection strategy adopted in this work, while the train, validation, and test subsets primarily characterize in-distribution discrimination rather than generalization to previously unseen CCSN morphologies. In addition, detector noise is nonstationary and glitch populations may evolve between observing periods. Future work should therefore investigate lower-SNR regimes, dedicated false-positive and false-negative diagnostics, waveform- or injection-level data partitioning, tests in which complete CCSN waveform families are withheld from training, and robustness across different observing periods. Overall, the present results show that supervised learning applied to cWB trigger-level information can provide a computationally lightweight classification and triage stage for single-interferometer CCSN burst searches, motivating further studies of generalization and detection efficiency before its use as a mature search component.

\section*{Acknowledgements}

ODA thanks the Brazilian Ministry of Science, Technology and Innovation and the Brazilian Space Agency (AEB), which supported the present work under PO 20VB.0009. He also thanks CNPq for grant number 310087/2021-0.

GMRB acknowledges financial support from the Coordenação de Aperfeiçoamento de Pessoal de Nível Superior (CAPES), through the Programa de Demanda Social (DS), process no. 88887.952441/2024-00.

YZ and MC are partially supported by the U.S. National Science Foundation through awards PHY-2606322 and PHY-2308693.

The authors are grateful for computational resources provided by the LIGO Laboratory and supported by the National Science Foundation Grants PHY-0757058 and PHY-0823459.



\newpage


\bibliographystyle{unsrtnat}
\bibliography{report}

\end{spacing}
\end{document}